\documentclass[sigconf, nonacm]{acmart}

\usepackage{pvldb}% VLDB/PVLDB formatting overrides, see pvldb.sty for details.
\usepackage{tabularx}

\usepackage{amsmath,booktabs,graphicx,url,array,tabularx,xcolor}
\usepackage{pifont}
\newcommand{\comp}[1]{\ding{\numexpr181+#1\relax}}% black circled number, as in Figure 1
\definecolor{stepblue}{HTML}{4040FF}
\DeclareRobustCommand{\step}[1]{\textcolor{stepblue}{\ding{\numexpr201+#1\relax}}}% blue circled number (sans serif), as in the figures
\newcommand{\notespace}{\ifhmode\unskip\space\fi}

\renewcommand\vldbdoi{XX.XX/XXX.XX}
\renewcommand\vldbpages{XXX-XXX}
\renewcommand\vldbavailabilityurl{https://github.com/alkane7/SemMV}

\newcommand{\sys}{SemMV}
\newif\ifshowtodos
\showtodostrue

\usepackage{tikz}
\usetikzlibrary{decorations.pathreplacing}
\usepackage{algorithm}
\usepackage[noend]{algpseudocode}

\makeatletter
\renewcommand{\sectionautorefname}{\S\@gobble}
\renewcommand{\subsectionautorefname}{\S\@gobble}
\renewcommand{\subsubsectionautorefname}{\S\@gobble}
\makeatother

\begin{document}
\title{SemMV: Materialized Views for Semantic Query Processing over Evolving Data}

\newcommand{\nusaffiliation}{%
  \affiliation{%
    \institution{National University of Singapore}
    \city{Singapore}
    \country{Singapore}}}

\author{Wanting Li}
\authornote{Equal contribution.}
\nusaffiliation
\email{wantingli@u.nus.edu}

\author{Hengze Lu}
\authornotemark[1]
\nusaffiliation
\email{hengzelu@u.nus.edu}

\author{Zixin Wei}
\authornotemark[1]
\nusaffiliation
\email{zixinwei@u.nus.edu}

\author{Shanghao Liu}
\nusaffiliation
\email{shanghao.liu@u.nus.edu}

\author{Yongjun He}
\correspondingauthor
\affiliation{%
  \institution{ETH Zurich}
  \city{Zurich}
  \country{Switzerland}}
\email{yongjun.he@inf.ethz.ch}

\author{Wenqi Jiang}
\nusaffiliation
\email{wenqi.jiang@nus.edu.sg}

%1 sentence per paragraph
% 1st: background

\begin{abstract}

Semantic query processing extends databases with semantic predicates evaluated by large language models (LLMs).
Since LLM inference dominates the cost of semantic queries, existing systems employ various query optimization strategies to reduce this cost.
Optimizing queries in isolation, however, overlooks redundant LLM calls across related queries that repeatedly access incrementally changing data.
Exploiting this redundancy poses three challenges: determining which prior results can be reused, efficiently evaluating the rows those results leave undecided, and deciding when to refresh stored results as data change.
In this paper, we present \sys{}, a system that reduces semantic query processing cost by reusing prior results through materialized views.
Specifically, \sys{} comprises four components to address the aforementioned challenges.
First, the validator conservatively judges relations between predicates to reduce the risk of incorrect reuse.
Second, the query rewriter translates these relations into execution plans that reuse stored decisions to eliminate redundant LLM calls.
Third, the two-sided scan algorithm reduces LLM calls on undecided rows, stopping when estimated precision and recall reach the specified target.
Fourth, the maintenance manager proactively refreshes a view only when the expected savings from its reuse outweigh the refresh cost.
Experiments on various real-world datasets and query workloads show that \sys{} achieves a 57\% reduction in total LLM calls and a 40\% reduction in average query latency compared with re-executing every query, while keeping recall and precision against reference labels within 1\% of the re-execution baseline.

\end{abstract}

\maketitle

% \vldbtopmatter
\pagestyle{plain}

\begingroup
\small\noindent\raggedright
\textbf{Artifact Availability:}\\
The source code, data, and/or other artifacts have
been made available at \url{\vldbavailabilityurl}.
\par
\endgroup
\sloppy
% !TeX root = main.tex
\section{Introduction}
\label{sec:intro}

% P1: Semantic queries and their cost
Semantic operators extend relational query processing with predicates that are stated in natural language and evaluated by a large language model (LLM)~\cite{patel2025lotus,liu2024palimpzest}.
Among them, the semantic filter (\texttt{sem\_filter}) returns the rows of a table that satisfy such a predicate.
For instance, an analyst can pose the predicate ``the review complains about shipping'' on a table of product reviews without encoding the meaning of a shipping complaint as a SQL condition.
The direct implementation of a semantic filter issues one model call per row, so that its cost grows linearly with the size of the table.

% P2: Existing approaches that reduce the cost of an individual query
Existing approaches reduce the cost of an individual semantic query.
Query optimizers select less expensive models and plans and reorder semantic operators~\cite{liu2024palimpzest,russo2026abacus,wei2026multi,liskowski2026cortex,sun2025quest,qi2026sema}; within an operator, approximate techniques cascade an inexpensive proxy model with the LLM, prune candidates by embeddings, or sample for aggregates~\cite{patel2025lotus,zeighami2025bargain,shankar2026task,jo2024thalamusdb,dai2024uqe}; and for the model calls that remain, inference-level techniques batch several rows into one prompt or share cached prompt prefixes among them~\cite{cheng2023batch,dorbani2025beyond,liu2025optimizing,zheng2026batchllm}.
Each of these techniques optimizes a query in isolation.

We observe that the cost can be reduced further by leveraging the redundancy among the queries of a workload.
For example, in analytical workflows, analysts may refine a question step by step, producing logically related filters on the same table, while the table may be updated between queries.
Executing every filter independently repeats model calls whose outcome the results of earlier filters already determine.
This redundancy offers two forms of reuse potential (P).
\textbf{(P1)~Redundancy across queries.}
Related filters decide many rows in the same way.
For instance, ``delivery is too slow'' implies ``the review complains about shipping'', so every review that an earlier filter rejected for the latter can be rejected for the former without a model call.
\textbf{(P2)~Redundancy across data versions.}
When the table changes, the result of an earlier filter becomes \emph{stale}, although it remains correct for every row that did not change.
Discarding a stale result forfeits the decisions for all unchanged rows, whereas recomputing it on the entire table repeats the model calls for these rows.

% P4: Challenges
Exploiting both forms of reuse potential poses three challenges: \textbf{(C1)} determining how queries relate, \textbf{(C2)} reusing earlier results efficiently, and \textbf{(C3)} keeping them up to date as the data changes.
\textbf{(C1)~Relation validation.}
Whether the result of an earlier filter can answer a new filter depends on how the two predicates relate, for instance whether one implies the other or whether they exclude each other.
This relation must be judged from the text of the two predicates, and errors are not equally harmful: a missed relation only forgoes savings, whereas a wrongly accepted relation yields wrong answers.
\textbf{(C2)~Efficient reuse.}
Even under a correct relation, an earlier result determines the answer for only part of the rows.
The remaining rows still require the model and can form most of the table.
The challenge is to save model calls on these rows as well, without degrading the quality of the answer.
\textbf{(C3)~Maintenance.}
When the table changes, bringing an earlier result up to date, which we call a \emph{refresh}, costs one model call for every changed row.
A refresh pays off only if the result is reused before the table changes again, so the system must decide which results to refresh and when.

% P6: Our approach
\begin{figure}[t]
  \centering
  \includegraphics[width=\columnwidth]{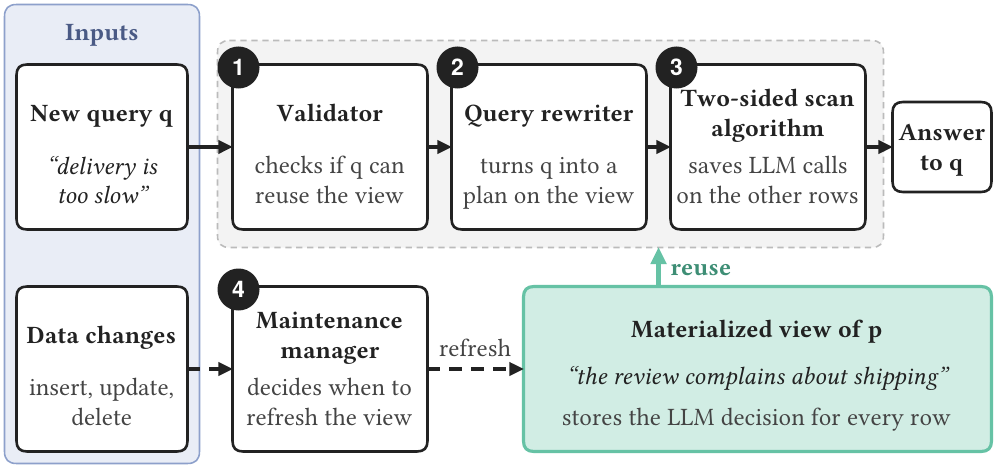}
  \Description{Block diagram with two rows. In the upper row, a new query passes through the validator, which checks whether the query can reuse the view, the query rewriter, which turns the query into a plan on the view, and the two-sided scan algorithm, which saves LLM calls on the remaining rows, and ends in the answer. In the lower row, data changes enter the maintenance manager, which decides when to refresh the materialized view. The materialized view stores the LLM decision for every row and is reused by the components of the upper row.}
  \vspace{-1.5em}
  \caption{Overview of \sys{} on an example.
  Upper row: answering a new query from a materialized view.
  Lower row: maintaining the materialized view under data changes.
  }
  \vspace{-1em}
  \label{fig:intro-overview}
\end{figure}
In this paper, we introduce \sys{}, a system that reduces the cost of semantic query processing by reusing the results of earlier filters (\autoref{fig:intro-overview}).
\sys{} stores the result of every filter, that is, the decision of the model for every row of the table, and we call this stored result a \emph{semantic materialized view} (MV).
The goal of \sys{} is to minimize the number of model calls of a workload, while the answer to every query meets a given quality target.
\sys{} consists of four components, which are shown in \autoref{fig:intro-overview}.
The \emph{validator}~(\comp{1}) addresses~(C1).
It conservatively judges the relation between the new predicate and the predicate of a materialized view, and verifies each relation that permits reuse with a \emph{counterexample check}, thereby reducing the risk of incorrect reuse.
The \emph{query rewriter}~(\comp{2}) turns each accepted relation into a plan that takes the answer for part of the rows from the materialized view and leaves only the remaining rows to the model.
The \emph{two-sided scan algorithm}~(\comp{3}) addresses~(C2).
It ranks these remaining rows with an inexpensive ranking model, splits the ranking at the estimated share of qualifying rows, and evaluates with the LLM only the rows near the split, until the estimated precision and recall reach the target.
The \emph{maintenance manager}~(\comp{4}) addresses~(C3).
It records the past reuses and refresh costs of every materialized view, refreshes only the materialized views whose predicted savings exceed their refresh cost, and merges successive changes of the table into one refresh.
In terms of the two forms of reuse potential, components \comp{1} to \comp{3} together realize reuse across queries and thus address~(P1), whereas component~\comp{4} addresses~(P2).

% P7: Benefits and contributions
We evaluate \sys{} on various real-world datasets and workload traces.
End-to-end experiments show that \sys{} achieves a 57\% reduction in total LLM calls and a 40\% reduction in average query latency compared with full re-execution, while recall and precision against reference labels deviate from the re-execution baseline by at most 0.5\% (\autoref{sec:eval:e2e}).
Component-level experiments further show that the validator attains an accuracy of 94.5\% on 219 predicate pairs, with its errors confined to missed relations, which forgo reuse but do not introduce incorrect reuse (\autoref{sec:eval:validation}), and that the two-sided scan algorithm eliminates 35.0\% of the model calls on the rows not determined by a materialized view at an average recall of 0.979 and precision of 0.986 relative to evaluating all of these rows with the LLM, both above the quality target of 0.95 (\autoref{sec:eval:algo}).

In summary, we make the following contributions.
\begin{itemize}
\item We identify redundancy across related queries and data versions, and characterize three challenges in exploiting it: relation validation, efficient reuse, and view maintenance.
\item We propose several techniques to address these challenges: a relation validator that conservatively judges the relation between two predicates and verifies it with a counterexample check, together with rewrite rules that turn each relation into a plan over a materialized view~(C1), a two-sided scan algorithm that reduces the model calls on the rows that a materialized view does not determine~(C2), and a history-based maintenance policy that decides for each stale materialized view whether and when to refresh it~(C3).
\item We build \sys{}, a system that combines these techniques to reuse semantic materialized views across related queries and data versions, and demonstrate its effectiveness across real-world datasets and diverse workloads.
\end{itemize}

% !TeX root = main.tex
\section{Background and Motivation}
\label{sec:background}

% related work
% definition should be included 

\subsection{Preliminaries}
\label{sec:background:prelim}

\paragraph{Semantic filters}
\label{sec:background:filter}
A \emph{semantic filter} applies a natural-language predicate $q$, such as ``the review complains about shipping'', to a table $T$. An LLM $M$, which we call the \emph{model}, decides for each row $r\in T$ whether $r$ satisfies $q$. We write $M(q,r)=1$ and say that the model \emph{accepts} $r$ for $q$ if it decides that $r$ satisfies $q$; otherwise, we write $M(q,r)=0$ and say that the model \emph{rejects} $r$. We call each decision a \emph{model call}. The answer of the filter is the set of rows that the model accepts, $\sigma_{q}(T)=\{r\in T\mid M(q,r)=1\}$. \emph{Fresh execution} computes $\sigma_q(T)$ with one model call per row. In the following, $q$ denotes the predicate of a new filter and $p$ the predicate of a view.

\paragraph{Semantic materialized views}
\label{sec:background:view}
A \emph{semantic materialized view}, or \emph{view} for short, stores the decisions of an earlier filter. Let $p$ be the predicate of that filter and $T_v$ the version of the table on which it was evaluated. The view $V=(p,T_v)$ stores the decision $M(p,r)$ for every row $r\in T_v$. It thereby divides $T_v$ into the rows that the model accepted for $p$, $V^{+}=\sigma_p(T_v)$, and the rows that it rejected for $p$, $V^{-}=T_v\setminus V^{+}$. The rows of $V^{-}$ must be stored explicitly, because a view that stores only its output cannot distinguish a rejected row from a row that was never evaluated.

\paragraph{Predicate relations}
\label{sec:background:relations}
A view can answer part of a new filter if the two predicates are related. Let $S_q$ denote the set of rows that satisfy $q$. We distinguish five relations of $q$ to $p$, each of which is defined by a condition on $S_q$ and $S_p$: \emph{equivalent}, \emph{subset}, \emph{superset}, \emph{exclusive}, and \emph{independent}. \autoref{tab:relations} gives the definition of each relation. For instance, ``delivery is too slow'' is a subset of ``the review complains about shipping'', since every review that satisfies the former also satisfies the latter.

The relation determines the rows for which the view answers $q$ without a model call. Consider a subset relation. A row of $V^{-}$ does not satisfy $p$ and therefore cannot satisfy $q$, so that a plan for $q$ can reject it without a model call. A row of $V^{+}$ satisfies $p$, but it may or may not satisfy $q$, so that the model must still evaluate it. We call the rows for which the view does not determine the answer the \emph{residual rows} $P$. For each relation, \autoref{tab:relations} lists the rows of the view that a plan for $q$ accepts or rejects without a model call, and the residual rows. Under an independent relation, all rows are residual, and the view is of no use.

\begin{table}[t]
  \caption{Relations of a new predicate $q$ to the predicate $p$ of a view $V$, and the rows of $V$ that a plan for $q$ accepts or rejects without a model call or leaves as residual rows $P$.}
  \vspace{-1em}
  \label{tab:relations}
  \small
  \begin{tabular}{@{}llccc@{}}
    \toprule
    Relation & Definition & Accept for $q$ & Reject for $q$ & $P$ \\
    \midrule
    equivalent & $S_q=S_p$ & $V^{+}$ & $V^{-}$ & $\emptyset$ \\
    subset & $S_q\subsetneq S_p$ & -- & $V^{-}$ & $V^{+}$ \\
    superset & $S_p\subsetneq S_q$ & $V^{+}$ & -- & $V^{-}$ \\
    exclusive & $S_q\cap S_p=\emptyset$ & -- & $V^{+}$ & $V^{-}$ \\
    independent & otherwise & -- & -- & $V^{+}\cup V^{-}$ \\
    \bottomrule
  \end{tabular}
\end{table}

\paragraph{Workload}
\label{sec:background:workload}
A \emph{workload} $\mathcal{W}$ is a sequence of semantic filters and \emph{write batches} on a table. A write batch inserts, updates, or deletes rows and turns the current version $T_i$ of the table into $T_{i+1}$. A view $V=(p,T_v)$ is \emph{stale} if $T_v$ is not the current version. The workloads of our benchmark are described in \autoref{sec:benchmark}.

\subsection{Motivation}

% P1: single-query optimizations and what they leave
Existing optimizations for semantic query processing~\cite{liu2024palimpzest,russo2026abacus,qi2026sema,patel2025lotus,zeighami2025bargain,shankar2026task} operate within an individual query and do not reuse model decisions across the queries of a data-evolving workload. Apart from caching identical computations, each query is processed from scratch; the cost of a workload therefore grows with the number of queries, even when they are closely related.

% P2: reuse potential across queries
The decisions stored in a view can replace part of the model calls of a new filter on the same table. Depending on the relation between the two predicates, a plan for $q$ takes the answers for $V^{-}$ (subset), for $V^{+}$ (superset or exclusive), or for all rows (equivalent) from the view and evaluates only the residual rows $P$ with the model (\autoref{tab:relations}). The saving thus grows with the share of rows that the view settles, but two conditions limit it. It holds only if the relation is correct, since the view settles rows without a model call (C1), and the residual rows can still form most of the table (C2).

% P3: reuse potential across data versions
Evolving data makes view maintenance a second source of cost, which has to be weighed against the saving from reuse. Every write batch renders the views on the table stale, and a stale view must be brought to the current version of the table before it is reused. Since the stored decisions remain valid for every unchanged row, this maintenance requires model calls only for the inserted and updated rows. The cost is nevertheless incurred for every view on the table and at every write batch, and it is recovered only if the view is reused before the next write batch (C3).

\subsection{Problem Statement}
\label{sec:background:statement}

\paragraph{Problem statement}
\label{sec:background:problem}
Given a workload $\mathcal{W}$, a set of views, and a target $\gamma\in(0,1]$, \sys{} chooses an execution plan for each filter and a maintenance action for each stale view, so as to minimize the total number of model calls, with the goal that the answer $A_q$ of each filter $q$ that reuses a view attains a residual recall and a residual precision of at least $\gamma$, which are defined below.

\paragraph{Answer quality}
\label{sec:background:metrics}
A plan that reuses a view calls the model only on the residual rows $P$, and it need not evaluate all of them (\autoref{sec:residual}). We therefore measure its answer $A_q$ against $\sigma_q(P)$, the residual rows that the model accepts. The \emph{residual recall} and the \emph{residual precision} of $A_q$ are
\begin{equation}
 R_P(A_q)=\frac{|A_q\cap\sigma_q(P)|}{|\sigma_q(P)|}
 \quad\text{and}\quad
 \operatorname{Prec}_P(A_q)=\frac{|A_q\cap\sigma_q(P)|}{|A_q\cap P|},
\end{equation}
where a ratio with a zero denominator is defined as one.

\section{System Overview}
\label{sec:overview}

\begin{figure}[t]
  \centering
  \includegraphics[width=\columnwidth]{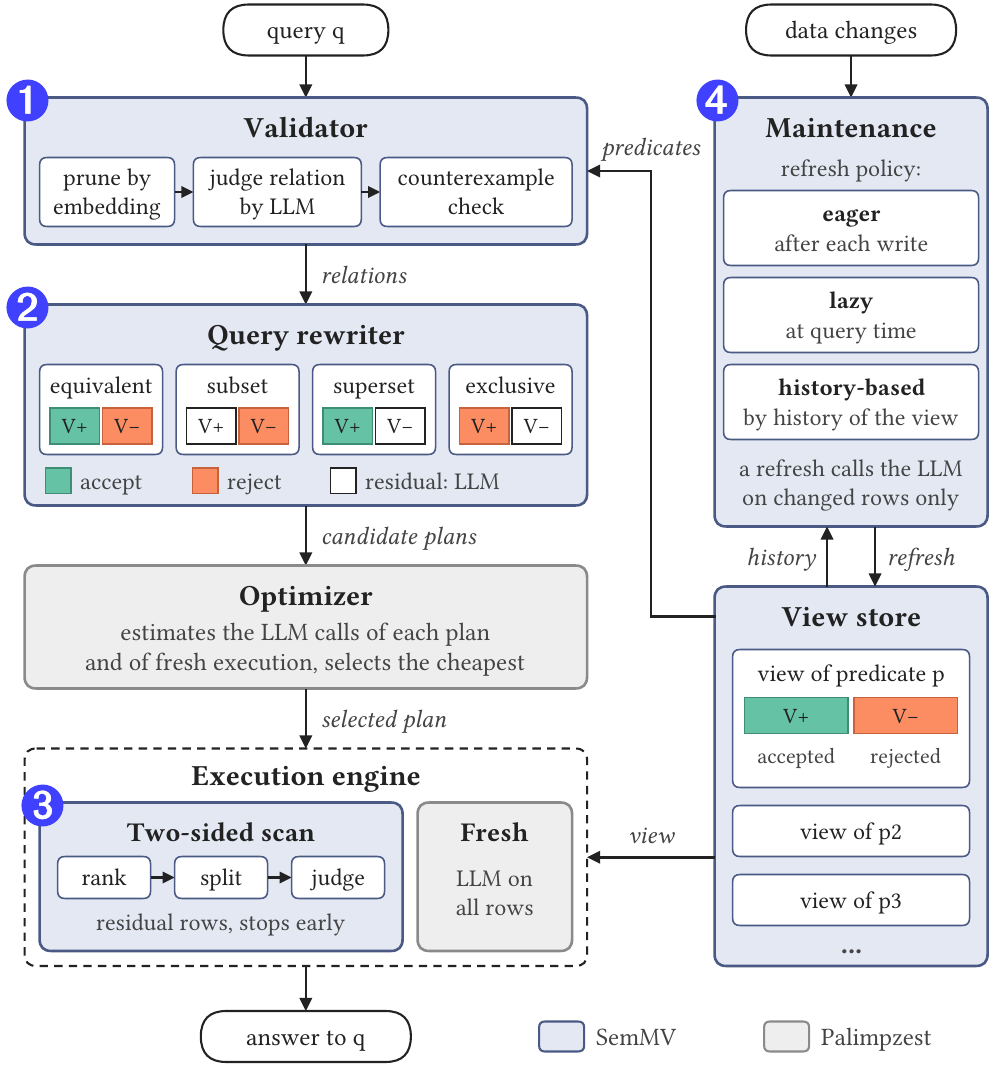}
  \vspace{-1.5em}
  \caption{Architecture of \sys{}: validator~(\step{1}), query rewriter~(\step{2}), two-sided scan algorithm~(\step{3}), and maintenance manager~(\step{4}).}
  \vspace{-1em}
  \Description{Block diagram. On the left, a query passes from top to bottom through the validator (prune by embedding, judge relation by LLM, counterexample check), the query rewriter (one rule for each of the relations equivalent, subset, superset, and exclusive), the optimizer, and the execution engine, which contains the two-sided scan (rank, split, judge) and fresh execution, and ends in the answer. On the right, data changes enter the maintenance manager, which offers the eager, lazy, and history-based refresh policies and refreshes the view store below it. The view store provides predicates to the validator and views to the execution engine.}
  \label{fig:system}
\end{figure}

\autoref{fig:system} shows the architecture of \sys{}, which is built on Palimpzest~\cite{liu2024palimpzest} and consists of a \emph{view store}, which holds the semantic materialized views, and four components that reuse and maintain these views.
For an incoming query, the \emph{validator}~(\step{1}) determines the relation between the predicate of the query and the predicates of the stored views (\autoref{sec:reuse:validation}), and the \emph{query rewriter}~(\step{2}) translates each accepted relation into a candidate plan that reuses the view (\autoref{sec:reuse:rewriting}).
The optimizer of Palimpzest selects among the candidate plans and fresh execution, and the execution engine evaluates the residual rows of the selected plan with the \emph{two-sided scan algorithm}~(\step{3}, \autoref{sec:residual}).
When the data changes, the \emph{maintenance manager}~(\step{4}) decides when to bring each stale view up to date (\autoref{sec:maintenance}).
The subsequent sections describe each of these components in detail, and \autoref{sec:related} compares \sys{} with concurrent approaches that reuse the results of earlier semantic filters.

\section{Relation-Based Query Rewriting}
\label{sec:reuse}

\sys{} reuses a stored view according to the relation of the query predicate $q$ to the view predicate $p$ (\autoref{tab:relations}).
The \emph{validator} (\autoref{sec:reuse:validation}) determines this relation and excludes the view from reuse if the two predicates are independent or the relation cannot be decided.
The \emph{query rewriter} (\autoref{sec:reuse:rewriting}) turns each accepted relation into a plan that takes the answers for part of the rows from the view and evaluates only the residual rows with the model.
We evaluate the validator in \autoref{sec:eval:validation} and the answer quality of the rewritten plans in \autoref{sec:eval:reuse}.

\subsection{Relation Validator}
\label{sec:reuse:validation}

The validator~(\step{1} in \autoref{fig:system}) infers the relation between $q$ and $p$ from the text of the two predicates.
It accesses neither source rows nor stored decisions, so its cost is independent of the table size.
Its design follows one principle.
The two possible errors are not equally harmful: a missed relation only forgoes savings, whereas a wrongly accepted relation causes the query to return wrong rows.
The validator therefore prefers to miss a relation rather than to accept a wrong one.
It first prunes the candidate views by embedding similarity, then judges the relation of each remaining view with one LLM prompt, and finally tries to refute every relation that allows reuse with a counterexample check.

\paragraph{Candidate pruning}
The candidate views of a semantic filter are the views that consist of a single semantic filter over the same table and schema and whose predicate reads the same fields as $q$.
Since relation judgment issues LLM calls for every candidate, the validator first prunes the candidates whose predicates are semantically distant from $q$.
It retains a view only if the cosine similarity between the embeddings of $q$ and $p$ is at least a threshold $\tau$.
Embedding similarity indicates topical relatedness, but neither containment nor exclusion.
It is therefore used only for pruning.

\paragraph{Relation judgment}
For each remaining view, the validator first asks an LLM for the relation of $q$ to $p$ with a single prompt.
The prompt leans toward no reuse whenever the evidence is unclear.
The prompt asks three yes/no questions: whether $q$ implies $p$, whether $p$ implies $q$, and whether the two predicates are disjoint.
A fixed rule computes the relation from the answers, and the model is instructed to answer no whenever it is uncertain.
The model is also asked to try to describe a row that violates an answer before answering yes, and contradictory answers result in no reuse.
For instance, ``delivery is too slow'' implies ``the review complains about shipping'', but not vice versa, since a shipping complaint may concern a lost package.
The validator therefore obtains the subset relation.

\paragraph{Counterexample check}
The counterexample check reduces the risk of incorrect reuse by independently verifying each relation that relation judgment outputs before the validator accepts it.
To this end, it searches for a counterexample, i.e., a row whose existence contradicts the relation.
The check is skipped for an independent relation, which does not allow reuse, and for two predicates with identical text.
The check proceeds in three steps.
\emph{First}, it formulates the violation condition that any valid counterexample must satisfy.
A subset relation, for example, holds if every row that satisfies $q$ also satisfies $p$; a row that satisfies $q$ but not $p$ violates it.
\emph{Second}, guided by this condition, it generates three candidate counterexamples with different LLM-based strategies---minimal satisfaction, an atypical case, and explicit negation---to cover diverse failure modes.
\emph{Third}, it verifies whether each generated candidate is a valid counterexample.
A generated row is not necessarily valid evidence, since it may contradict itself or merely declare the property in question instead of describing facts.
Each candidate is therefore verified by three LLM calls issued in parallel.
Two calls evaluate it on $q$ and on $p$ independently.
The third call checks that the candidate is coherent, i.e., none of its statements contradicts another, and realistic, i.e., it describes facts as a genuine row of the table would.
A candidate is a valid counterexample only if it passes the screen and the two evaluations show that it meets the violation condition.
The validator rejects the relation if the check finds a valid counterexample or if one of its calls fails, and accepts it otherwise.
For instance, a record that complains about a lost package is a counterexample to the wrong relation that ``the review complains about shipping'' implies ``delivery is too slow''.
The check can only remove reuse and never turns one relation into another.
Its price is that a correct relation is rejected when a record is wrongly judged to be a counterexample.
In that case, the query is answered by fresh execution, which forgoes the savings but does not affect the answer.

\subsection{Query Rewriter}
\label{sec:reuse:rewriting}

The query rewriter~(\step{2} in \autoref{fig:system}) translates each accepted relation into a rewritten plan.
Recall that a view divides the rows on which it was evaluated into the rows $V^{+}$ that the model accepted for $p$ and the rows $V^{-}$ that it rejected (\autoref{sec:background:view}).
Depending on the relation, the view determines the answer to $q$ for the rows in $V^{+}$, in $V^{-}$, or in both (\autoref{tab:relations}), and the plan adopts these answers without a model call, so that the model evaluates only the residual rows.

\paragraph{Rewrite rules}
We describe the rewrite for each relation in turn; in the examples, $p$ = ``the review complains about shipping''.
(1)~Equivalent ($S_q=S_p$).
The stored decisions are the answer to $q$: the plan accepts $V^{+}$ and rejects $V^{-}$, and no residual rows remain.
(2)~Subset ($S_q\subsetneq S_p$), e.g., $q$ = ``delivery is too slow''.
A row that the view rejected cannot satisfy $q$, so the plan rejects $V^{-}$, and $V^{+}$ forms the residual rows.
(3)~Superset ($S_p\subsetneq S_q$), e.g., $q$ = ``the review reports a problem with the order''.
A row that the view accepted also satisfies $q$, so the plan accepts $V^{+}$, and $V^{-}$ forms the residual rows.
(4)~Exclusive ($S_q\cap S_p=\emptyset$), e.g., $q$ = ``the review does not mention shipping''.
A row that the view accepted cannot satisfy $q$, so the plan rejects $V^{+}$, and $V^{-}$ forms the residual rows.
In every case, the number of model calls is bounded by the number of residual rows rather than by the size of the table.

\paragraph{Plan selection}
The rewriter adds each rewritten plan, which uses a single view, as an alternative to fresh execution (\autoref{sec:background:filter}), which always remains available.
The optimizer (\autoref{sec:overview}) estimates the number of model calls of each plan.
For a rewritten plan, the estimate accounts for the two-sided scan algorithm, which judges only part of the residual rows (\autoref{sec:residual}), with a fraction of judged residual rows that is fixed in advance for each relation type.
The optimizer then selects the plan with the lowest estimate.

\section{Two-Sided Scan Algorithm for Residual Rows}
\label{sec:residual}

In this section, we introduce the two-sided scan algorithm~(\step{3} in \autoref{fig:system}), which reduces the number of model calls that a rewritten plan spends on its residual rows.
The algorithm ranks the residual rows with an inexpensive ranking model and calls the LLM only on the rows whose decision the ranking leaves uncertain, while the answer is estimated to meet the quality target $\gamma$ (\autoref{sec:background:problem}). 
In the following, we call the residual rows $P$ the \emph{pool}.
A row of the pool is \emph{judged} once the LLM $M$ has evaluated $q$ on it (\autoref{sec:background:filter}), and it is a \emph{positive} if $M$ accepts it and a \emph{negative} otherwise.

\begin{figure}[t]
  \centering
  \includegraphics[width=\columnwidth]{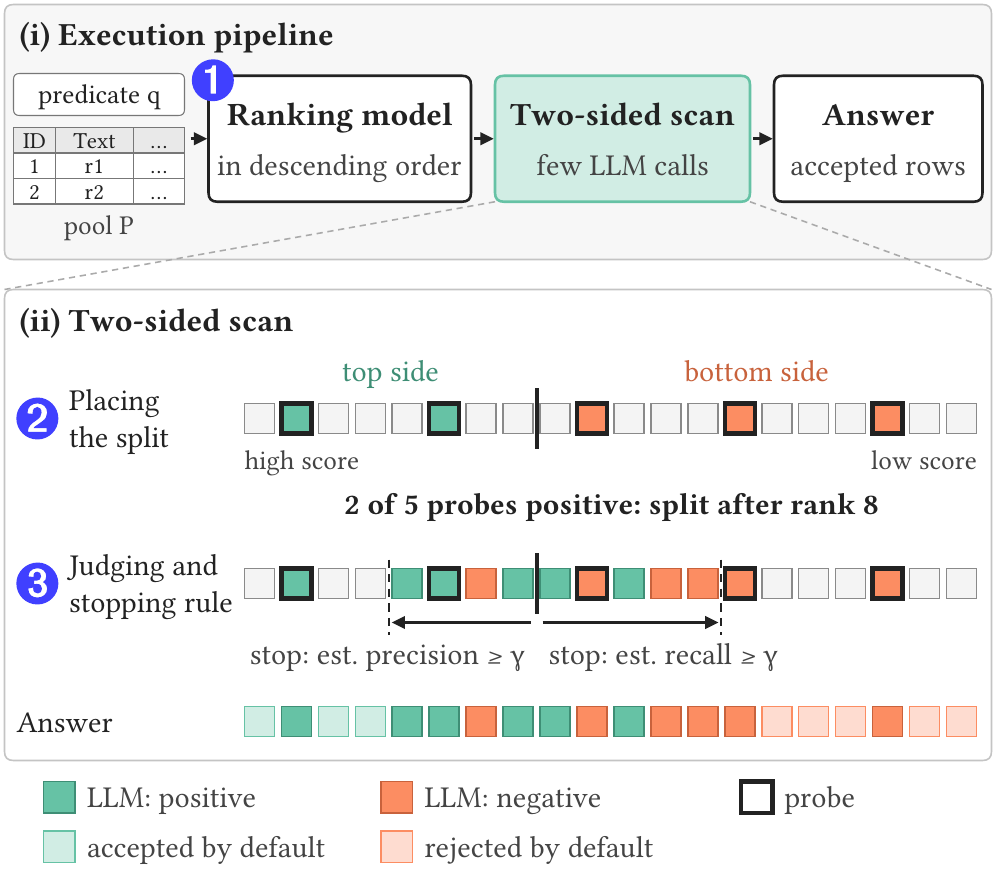}
  \vspace{-1.5em}
  \caption{The two-sided scan algorithm on an example pool of 20 rows: ranking~(\step{1}), split placement~(\step{2}), and judging outward from the split until the stopping rule holds~(\step{3}). An unjudged row keeps the default decision of its side.}
  \vspace{-1em}
  \Description{The upper panel shows a pipeline: a predicate and a table of residual rows enter a ranking model, followed by the two-sided scan and the answer.
  The lower panel expands the two-sided scan into three aligned rows of 20 cells, ordered by score from high to low.
  In the first row, five evenly spaced probe cells are colored as positive or negative, and a vertical line marks the split after the eighth cell.
  In the second row, the cells next to the split are also colored, with arrows pointing outward to a stopping boundary on each side.
  In the third row, the remaining cells of the top side are marked as accepted by default and those of the bottom side as rejected by default.}
  \label{fig:two-sided}
\end{figure}

% P2: overview and roadmap
\autoref{fig:two-sided} illustrates the algorithm.
The algorithm proceeds in three steps.
First, it ranks the pool with the ranking model (\step{1}, \autoref{sec:residual:ranking}).
Second, it estimates the share of positives in the pool and splits the ranking at the corresponding rank (\step{2}, \autoref{sec:residual:split}).
The rows above the split are accepted and the rows below it are rejected, unless the LLM judges them otherwise.
Since the ranking is least reliable close to the split, the algorithm judges the rows next to the split first and moves outward on both sides.
Third, a stopping rule ends the judging on the top side once the estimated precision of the answer reaches the target $\gamma$, and on the bottom side once the estimated recall reaches $\gamma$ (\step{3}, \autoref{sec:residual:stopping}).
We evaluate the cost and the answer quality of the algorithm in isolation in \autoref{sec:eval:algo}.

\subsection{Ranking}
\label{sec:residual:ranking}

The ranking orders the pool so that the rows that are most likely to be positives come first (\step{1} in \autoref{fig:two-sided}).
We obtain this order from an off-the-shelf \emph{cross-encoder reranker}~\cite{nogueira2019passage}, a pretrained language model that is substantially smaller than the LLM and is trained to estimate the relevance of a document to a query.
The reranker encodes the predicate and a row jointly and outputs a relevance score, which is the difference between the logits that it assigns to the answers ``yes'' and ``no'' when asked whether the row satisfies the predicate.
A higher score thus indicates that the row is more likely to satisfy the predicate.
The score requires a single forward pass, at a cost that is small relative to that of a model call.
The ranking sorts the pool by this score in descending order, and only the resulting order is used, not the scores themselves.

\subsection{Placing the Split}
\label{sec:residual:split}

The split divides the ranking into a \emph{top side}, whose rows are accepted by default, and a \emph{bottom side}, whose rows are rejected by default.
Ideally, the top side consists of exactly the positives.
Since the number of positives is unknown, the algorithm estimates it from a small sample (\step{2}).
It picks a few rows that are spread evenly over the ranking, for example every 100th row, and lets the LLM judge them.
We call these rows \emph{probes}.
The algorithm takes the fraction of positives among the probes, denoted by $\hat{\pi}$, as an estimate of the fraction of positives in the pool.
Multiplying $\hat{\pi}$ by the size of the pool gives the estimated number of positives, $s = \operatorname{round}(\hat{\pi}\,|P|)$.
The algorithm places the split directly below the $s$-th row of the ranking: the $s$ highest-ranked rows form the top side, and all other rows, which are ranked lower, form the bottom side.

Since the split is only estimated, the default decisions are not all correct: the top side may contain negatives, and the bottom side may contain positives.
Such rows are most frequent close to the split, where the ranking separates positives from negatives least clearly.
The algorithm therefore judges the rows of each side in order of their distance from the split, alternating between the two sides (\step{3}), and the decision of the LLM replaces the default decision of every judged row.
The stopping rule determines how far this judging extends on each side (\autoref{sec:residual:stopping}).

\subsection{Stopping Rule}
\label{sec:residual:stopping}

The stopping rule decides for each side when to stop judging, reducing the number of LLM calls while preserving the estimated quality of the answer at the target $\gamma$.
We call a row an \emph{error} of its side if its decision differs from the default of the side, that is, a negative on the top side or a positive on the bottom side.
The LLM corrects every judged error by replacing the default decision.
An unjudged error, however, remains in the answer: on the top side it is a false positive, and on the bottom side a false negative.

\paragraph{Error rate of a side}
To decide whether a side can stop, the algorithm estimates the \emph{error rate} $\rho$ of the side, that is, the fraction of errors among its unjudged rows.
Since these rows are not judged, the algorithm infers $\rho$ from the most recently judged rows of the side.
This inference rests on one assumption: along each side, the error rate does not increase with the distance from the split.
The unjudged rows lie farther from the split than the judged rows, so their error rate is then no higher than that of the most recently judged rows.
The algorithm computes two estimates and uses the smaller one.
The first is a nominal 95\% upper bound on the error rate, the \emph{Jeffreys bound}~\cite{brown2001interval}, which the algorithm computes over several numbers of the most recently judged rows and of which it keeps the smallest.
The second is the mean error rate over a fixed number of the most recently judged rows, which we call the \emph{mean window}.
An upper confidence bound decreases only slowly with the number of judged rows: even after 100 judged rows without any error, the Jeffreys bound is still 1.9\%.
On a side with many unjudged rows, the bound alone therefore keeps the side open long after its errors have become rare.
The mean window lets such a side stop earlier, at the price of a less cautious estimate (\autoref{sec:eval:ablation}).

\paragraph{Stopping condition}
Each side stops on one measure of the answer for the whole pool: the top side on the estimated precision, and the bottom side on the estimated recall.
A side stops once its measure reaches the target $\gamma$.
The reason is that the unjudged rows of the top side are accepted without a judgment and can therefore only lower the precision, whereas the unjudged rows of the bottom side are rejected without a judgment and can therefore only lower the recall.
Let $J^{+}$ be the judged rows that the LLM accepts, on either side, and let $U_{\mathit{top}}$ and $U_{\mathit{bot}}$ be the unjudged rows of the top side and of the bottom side.
The answer for the pool consists of $J^{+}$ and $U_{\mathit{top}}$.
Since the judged rows carry the decision of the LLM, the answer can only be wrong on the unjudged rows: a negative in $U_{\mathit{top}}$ is a false positive, and a positive in $U_{\mathit{bot}}$ is a false negative.
With the error rates $\rho_{\mathit{top}}$ and $\rho_{\mathit{bot}}$ of the two sides, the algorithm estimates the numbers of false positives, false negatives, and true positives of the answer as
\begin{equation}
  \widehat{FP} = \rho_{\mathit{top}}\,|U_{\mathit{top}}|, \quad \widehat{FN} = \rho_{\mathit{bot}}\,|U_{\mathit{bot}}|, \quad \widehat{TP} = |J^{+}| + |U_{\mathit{top}}| - \widehat{FP}.
\end{equation}
The top side stops when the estimated precision $\widehat{TP}/(\widehat{TP} + \widehat{FP})$ reaches $\gamma$, and the bottom side stops when the estimated recall $\widehat{TP}/(\widehat{TP} + \widehat{FN})$ reaches $\gamma$.
A side also stops when all of its rows are judged, and the algorithm ends and returns the answer when both sides have stopped.
Both estimates refer to the decisions of $M$, the only source of labels that is available at run time.

\section{Semantic View Maintenance}
\label{sec:maintenance}

The maintenance manager of \sys{}~(\step{4} in \autoref{fig:system}) maintains the stored views in a data-evolving workload. In such a workload, each write batch produces a new version of a table, and every view computed on an earlier version becomes stale (\autoref{sec:background:workload}). We refer to bringing a stale view up to date as a \emph{refresh}. Re-evaluating the entire table would repeat the model calls for the rows that a write batch leaves unchanged, and the timing of a refresh determines whether its model calls are spent before any query needs the view or are added to the latency of the query that reads it. 

Semantic view maintenance requires deciding (1) \emph{which rows} to re-evaluate with the model and (2) \emph{when} to refresh a view, two questions that also arise in conventional relational view maintenance.
In relational databases, incremental maintenance derives changes to a view from changes to its base tables~\cite{blakeley1986efficiently,gupta1995maintenance}, skipping updates that cannot affect the view~\cite{blakeley1989updating}.
Eager and lazy maintenance determine when to apply these changes: with the base-table updates or by the time a query accesses the view~\cite{colby1996deferred,zhou2007lazy}.
Cost-based approaches additionally consider whether the benefit of keeping a view up to date outweighs its maintenance cost~\cite{kotidis1999dynamat}.

% Start with maintenance policies
\sys{} uses incremental refresh under all three maintenance policies.
Since a semantic filter evaluates each row independently, a refresh retains decisions for unchanged rows, removes deleted rows, and invokes the model only for rows inserted or updated in the input fields of the filter since the previous refresh.
We call a write batch \emph{relevant} to a view if it introduces such rows requiring model evaluation.
To determine when to refresh a view, \sys{} supports three policies: (1)~eager, (2)~lazy, and (3)~history-based, with the history-based policy being the default.
We compare the three policies in \autoref{sec:eval:e2e:maintenance}.
These policies offer different trade-offs between maintenance LLM calls and query delay:

% \vspace{-1em}
\paragraph{(1) Eager maintenance}
The eager policy refreshes every affected view after each relevant write batch.
Performing refreshes before queries access the views reduces on-demand refresh delays, but spends model calls even on views that no subsequent query reuses.

% \vspace{-1em}
\paragraph{(2) Lazy maintenance}
The lazy policy leaves a view stale until a query selects it for reuse.
It then refreshes the selected view before executing the query.
This avoids refreshing views that are never reused, but makes queries wait for the refreshes they require.

\paragraph{(3) History-based maintenance}
The history-based policy uses past reuse and refresh costs to choose between eager and lazy behavior for each view.
By refreshing selected views in advance, it aims to reduce query delays compared with lazy maintenance, while deferring other views to save maintenance calls compared with eager maintenance.
It can still spend calls on views that are never reused and delay queries that access deferred views.
Since views differ in how often they are reused and 
how often they are affected by data changes, different views may benefit from different decisions. 
% 
%
% Example
% 
For example, if a view that is reused after almost every relevant write batch is left stale, 
almost every query that reuses it waits for a refresh, 
whereas a view that is rarely reused may never be read after it is refreshed.
% 
% When making the decision -> what is the decision
% -> what will every decision do
After every relevant write batch, the policy therefore decides for each affected view whether to refresh it now or to leave it stale. 
If it decides to refresh the view, \sys{} incrementally refreshes the view in the background. Otherwise, the view remains stale 
until a new decision is made for it or until it is read by a query, in which case the query refreshes it first. If the decision remains to leave the view stale and no query 
reads it, the view is never refreshed and costs no model calls. Either way, every answer is computed on the current version of the
table; the decision only determines whether the refresh is paid in the background, by a query that reads the view, or not at all.
The policy therefore considers whether the view is worth keeping up to date.  
To this end, it compares the benefit of the view, 
that is, the cost that its reuses save, 
with its maintenance cost, that is, the cost of its refreshes, 
and refreshes the view if
\begin{equation}
  f_{\mathit{reuse}} \cdot b > f_{\mathit{write}} \cdot c ,
\end{equation}
where $f_{\mathit{reuse}}$ and $f_{\mathit{write}}$ are the numbers of reuses and relevant write batches that are expected in the near future, 
$b$ is the average estimated cost that a reuse saves, 
and $c$ is the average refresh cost per relevant write batch. 
The rule thus refreshes views that are reused often relative to how often they change, 
and leaves stale those that change often but are rarely reused.
\sys{} estimates $f_{\mathit{reuse}}$ and $f_{\mathit{write}}$ from the recent history of the view, 
where $f_{\mathit{reuse}}$ and $f_{\mathit{write}}$ are weighted averages that give more weight to recent observations.

 \section{Benchmark Design}
\label{sec:benchmark}

To evaluate how \sys{} reuses and maintains semantic materialized views, we construct a benchmark where both the queries and the underlying data change over time. Existing benchmarks for semantic query processing evaluate individual queries on static data~\cite{lao2026sembench,su2026lrobench} and therefore do not suffice. We first select tables from different domains so that the filters operate on different kinds of text. We vary how queries relate to one another: some queries repeat, narrow, or broaden an earlier query, while others are independent. 
We also vary the order and arrival times of queries and interleave them with inserts, updates, and deletes, so that related queries may run on different versions of the same table.

\subsection{Data Sources}

We select five tables from three different domains (Table~\ref{tab:data_sources}).
Amazon Reviews~\cite{hou2026bridging} is a collection of product reviews written by users, which includes titles, review text and structured metadata such as ratings. We sample 3,180 reviews proportionally by star rating.
PubMed~\cite{pubmed} is a database of biomedical literature containing article titles, abstracts, and structured metadata such as publication years. We sample 3,000 papers published 
% in 2018 to 2021.
between 2018 and 2021.
Artificial Intelligence Stack Exchange~\cite{stackexchange_ai} is a question-answering community containing questions, answers, and comments, with structured metadata. We sample 3,000 questions proportionally by year and retain the corresponding answers and comments.

\begin{table}[t]
    \centering
    \caption{Data sources and table sizes.}
    \vspace{-1em}
    \label{tab:data_sources}
    \begin{tabular*}{\columnwidth}
        {@{\extracolsep{\fill}}llrl@{}}
        \toprule
        Dataset & Table & \# Rows & Text Fields \\
        \midrule
        Amazon Reviews & Reviews   & 3,180 & title, review text \\
        PubMed         & Articles  & 3,000 & title, abstract \\
        Stack Exchange & Questions & 3,000 & title, body \\
        Stack Exchange & Answers   & 3,339 & body \\
        Stack Exchange & Comments  & 7,317 & body \\
        \bottomrule
    \end{tabular*}
\end{table}

\subsection{Semantic Queries}

Each query in the benchmark applies a natural-language predicate to a single table.
The semantic predicates use the text fields listed in Table~\ref{tab:data_sources}.
For example, \texttt{SEM\_FILTER(REVIEW\_TEXT, `wrong number item')} selects reviews reporting an incorrect delivered quantity.

The semantic predicate collection covers five kinds of relations: equivalent, subset, superset, exclusive, and independent.
For example, reviews that report an incorrect quantity form a subset of those that report an issue.
We design these relations to evaluate how systems make use of them to improve efficiency.

We use \texttt{DeepSeek-V4.1-Flash}~\cite{deepseekai2026deepseekv41flash} to label each row--predicate pair as \texttt{True}, \texttt{False}, or \texttt{Uncertain}.
We then manually review labels that violate a specified predicate relation and correct them.

To assess label quality, we randomly sample $300$ row--predicate pairs across the five tables for independent human validation.
Two annotators with relevant domain knowledge independently label each pair without seeing its reference label.
They agree on $94.00\%$ of the pairs (Cohen's $\kappa = 0.8435$~\cite{cohen1960coefficient}).
%
% After resolving their disagreements, 
%
After the annotators resolved their disagreements,
280 of the 300 original reference labels matched the human labels exactly. The annotators judged five cases \texttt{Uncertain}, for which either binary label was considered acceptable. Under this criterion, 95.0\% of the reference labels were consistent with the human judgments
($95\%$ CI: $91.92\%$--$96.95\%$).

\subsection{Workload Traces}

The benchmark consists of $10$ different traces.
A trace specifies an initial data state, an ordered list of both history and execution.
History represents the previously observed workload, while execution represents the subsequent workload used to evaluate reuse and maintenance.
History and execution contain queries and write batches, including insertions, updates, and deletions.
In addition, each event in the execution phase carries a timestamp that specifies when the query or write batch arrives during replay.

We provide the $10$ traces in two groups.
Group A emphasizes query patterns, while group B emphasizes data changes and differs in write patterns and trace lengths.
Each trace also provides candidate MV definitions linked to specific history queries and their source data states.
Table~\ref{tab:workload_traces} summarizes all ten traces in detail.

\begin{table}[t]
    \centering
    \setlength{\tabcolsep}{3pt}
    \caption{Workload trace statistics.
    Q and W denote query events and write batches, respectively.}
    \vspace{-1em}
    \label{tab:workload_traces}
    \begin{tabularx}{\linewidth}
        {@{}l>{\raggedright\arraybackslash}Xrrr@{}}
        \toprule
        Trace & Scenario & Hist. (Q/W) & Exe. (Q/W) & \# MVs \\
        \midrule
        A1 & Repeated queries             & 16/4  & 8/2   & 4 \\
        A2 & Progressive drill-down       & 16/8  & 7/4   & 6 \\
        A3 & Progressive roll-up          & 18/8  & 7/5   & 6 \\
        A4 & Independent queries          & 14/6  & 6/4   & 5 \\
        A5 & Topic shift and return       & 14/6  & 24/14 & 3 \\
        \midrule
        B1 & Frequent small changes       & 16/10 & 16/10 & 6 \\
        B2 & Periodic bulk changes        & 16/12 & 32/24 & 6 \\
        B3 & Append-only arrivals         & 16/8  & 32/16 & 6 \\
        % B4 & Structured attribute updates & 16/8  & 16/8  & 7 \\
        B4 & Metadata updates & 16/8  & 16/8  & 6 \\
        B5 & Cascading changes            & 16/8  & 16/8  & 6 \\
        \bottomrule
        \end{tabularx}
\end{table}

\section{Experimental Evaluation}
\label{sec:evaluation}

\begin{figure}[t]
  \centering
  \includegraphics[width=\columnwidth]{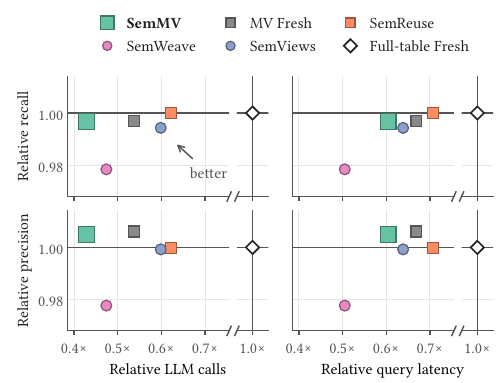}
  \Description{Four scatter plots in a two-by-two grid. The horizontal axes show the LLM calls (left column) and the query latency (right column) relative to Full-table Fresh; the vertical axes show the relative recall (upper row) and the relative precision (lower row). Each plot contains one mark for each of \sys{}, MV Fresh, SemReuse, SemWeave, and SemViews, and a reference mark for Full-table Fresh at 1.0. \sys{} has the fewest relative LLM calls at a relative recall and precision close to 1; SemWeave has the lowest relative latency and a relative recall and precision of about 0.98.}
  \vspace{-1.5em}
  \caption{LLM calls, query latency, and result quality of the end-to-end experiment, relative to Full-table Fresh on the same execution engine. Circles: LOTUS engine; squares: Palimpzest engine.
  }
  \vspace{-1em}
  \label{fig:e2e-tradeoff}
\end{figure}

We first evaluate \sys{} end to end (\autoref{sec:eval:e2e}).
We then evaluate the components of \sys{}: the relation validator (\autoref{sec:eval:validation}) and the two-sided scan algorithm (\autoref{sec:eval:algo}) in isolation, and the maintenance manager, whose effect depends on the data changes of a workload, within the end-to-end evaluation (\autoref{sec:eval:e2e:maintenance}).

\subsection{Experimental Setup}
\label{sec:eval:setup}

\paragraph{Benchmark and LLM deployment}
All experiments use the benchmark of \autoref{sec:benchmark}, whose ten workload traces each consist of a History stage followed by an Execution stage. The LLM is Llama-3.3-70B-Instruct~\cite{grattafiori2024llama,llama33modelcard} at temperature 0, served by vLLM~\cite{kwon2023efficient} on four NVIDIA H100 GPUs with a batch size of 32; the auxiliary models of all systems are co-located with the LLM on these GPUs.

\paragraph{\sys{}}
\sys{} performs candidate pruning with BGE-large-en-v1.5~\cite{xiao2024cpack,bgelargeenv15modelcard} at a similarity threshold of $\tau=0.55$ and uses a quality target of $\gamma=0.95$ and, unless stated otherwise, the history-based maintenance policy (\autoref{sec:maintenance}); its two-sided scan algorithm ranks the residual rows with Qwen3-Reranker-4B~\cite{zhang2025qwen3}, judges 32 probes, and estimates the error rate with a 95\% Jeffreys bound over windows of at least 50 judged rows and with a mean window of 200 rows.

\paragraph{Baselines}
\emph{Full-table Fresh} evaluates each query over the entire table without reuse. \emph{MV Fresh} is \sys{} without the two-sided scan algorithm and thus evaluates all residual rows with the LLM. We further compare with three existing reuse systems, SemViews~\cite{hassanzadeh2026semviews}, SemWeave~\cite{mahmood2026semweave}, and SemReuse~\cite{trantruong2026semreuse}, each with its default parameters and, where applicable, a quality target of 0.95. SemViews is run without its helper model, which is reported to be prohibitively slow when scoring every row~\cite{hassanzadeh2026semviews}, and SemWeave with the implementation released with SemViews. SemReuse and MV Fresh are built on the Palimpzest engine, as is \sys{}, and SemViews and SemWeave on the LOTUS engine~\cite{patel2025lotus}.

\paragraph{Metrics}
Cost is measured by the number of LLM calls issued and, where reported, the number of input tokens consumed. Quality is measured by recall and precision.

\subsection{End-to-End Performance}
\label{sec:eval:e2e}

This experiment assesses whether \sys{} reduces the cost of processing a complete workload while preserving the quality of the query results.
To this end, we (i)~compare \sys{} against full re-execution and against existing reuse systems, (ii)~quantify the contribution of reuse, by relation and by the two-sided scan algorithm, together with the overhead that it introduces, and (iii)~compare the eager, lazy, and history-based maintenance policies.

\paragraph{Settings}
All systems start the Execution stage of each trace with the same views built in the History stage and are measured on the Execution stage only (164 queries, 95 write batches).
Events are replayed sequentially at their arrival timestamps, and the \emph{query latency}, from the arrival of a query to its result, thus includes the queueing delay.
Cost is summed over the traces and includes the calls for validation and maintenance.
Recall and precision are computed against the reference labels of the benchmark, hereafter the ground truth (GT), and are, like the query latency, macro-averaged across traces.
Every system is reported relative to Full-table Fresh on its own engine, since the two engines issue different prompts.

\begin{table}[t]
  \caption{End-to-end cost, latency, and result quality on the ten traces, grouped by execution engine. Second line of a system: value relative to Full-table Fresh on the same engine.}
  \vspace{-1em}
  \label{tab:e2e}
  % Generated by figures/q1/make_q1.py from latency-result.xlsx: the tabular of Table 4, set by 7-evaluation.tex.
\small%
\setlength{\tabcolsep}{4pt}%
\begin{tabular*}{\linewidth}{@{}l@{\extracolsep{\fill}}rrrr@{}}
\toprule
System & LLM calls (K) & Latency (s) & Recall (\%) & Precision (\%) \\
\midrule
\multicolumn{5}{@{}l}{\emph{LOTUS engine~\cite{patel2025lotus}}} \\
Full-table Fresh & 466 & 60.94 & 93.11 & 65.86 \\
SemViews~\cite{hassanzadeh2026semviews} & 279 & 38.92 & 92.58 & 65.81 \\
 & (0.60$\times$) & (0.64$\times$) & (0.994) & (0.999) \\[1pt]
SemWeave~\cite{mahmood2026semweave} & 221 & 30.78 & 91.10 & 64.39 \\
 & (0.47$\times$) & (0.51$\times$) & (0.978) & (0.978) \\[1pt]
\midrule
\multicolumn{5}{@{}l}{\emph{Palimpzest engine~\cite{liu2024palimpzest}}} \\
Full-table Fresh & 466 & 56.75 & 93.84 & 59.16 \\
SemReuse~\cite{trantruong2026semreuse} & 290 & 40.13 & 93.85 & 59.15 \\
 & (0.62$\times$) & (0.71$\times$) & (1.000) & (1.000) \\[1pt]
MV Fresh & 250 & 37.97 & 93.56 & 59.52 \\
 & (0.54$\times$) & (0.67$\times$) & (0.997) & (1.006) \\[1pt]
\textbf{\sys{}} & \textbf{199} & \textbf{34.29} & \textbf{93.54} & \textbf{59.45} \\
 & \textbf{(0.43$\times$)} & \textbf{(0.60$\times$)} & \textbf{(0.997)} & \textbf{(1.005)} \\[1pt]
\bottomrule
\end{tabular*}%

\end{table}

\subsubsection{Overall Cost and Quality}
\label{sec:eval:e2e:overall}

\textit{Relative to full re-execution, \sys{} substantially reduces cost while preserving result quality.}
\autoref{fig:e2e-tradeoff} and \autoref{tab:e2e} report every system relative to Full-table Fresh on the same execution engine.
\sys{} issues 57\% fewer LLM calls (199K vs.\ 466K), consumes 56\% fewer input tokens, and lowers the average query latency by 40\% (34.29\,s vs.\ 56.75\,s).
Its recall and precision against the GT amount to 0.997 and 1.005 of those of Full-table Fresh, respectively; both thus deviate by at most 0.5\%.
Quality is preserved because reused decisions are outputs of the LLM rather than of a proxy model, reused only under accepted relations, and the two-sided scan algorithm targets $\gamma$ on the residual rows (\autoref{sec:eval:algo}).

\textit{Compared with existing reuse systems, \sys{} achieves the most favorable trade-off among cost, latency, and result quality.}
It incurs the lowest LLM cost of all systems and, among the systems that preserve result quality, also the lowest query latency.
\sys{} issues 0.43$\times$ the LLM calls of Full-table Fresh, compared with 0.47$\times$ to 0.62$\times$ for the other systems, and consumes 0.44$\times$ the input tokens, compared with 0.51$\times$ to 0.63$\times$.
Its relative query latency of 0.60$\times$ is lower than that of SemViews (0.64$\times$) and SemReuse (0.71$\times$).
SemReuse and SemViews incur a higher cost because both certify their answers with LLM calls on sampled rows, and SemViews uses views of other predicates only to order rows rather than to answer them.
SemWeave issues nearly as few calls as \sys{} (0.47$\times$) and attains a lower latency (0.51$\times$), since it judges relations with a single prompt and ranks no rows.
However, 36 of its 164 queries reuse a view under an incorrect relation.
Consequently, both its recall and its precision fall 2.2\% below those of Full-table Fresh, whereas all other systems remain within 0.7\%.

\subsubsection{Savings and Overhead of Reuse}
\label{sec:eval:e2e:contribution}

\begin{figure}[t]
  \centering
  \includegraphics[width=\columnwidth]{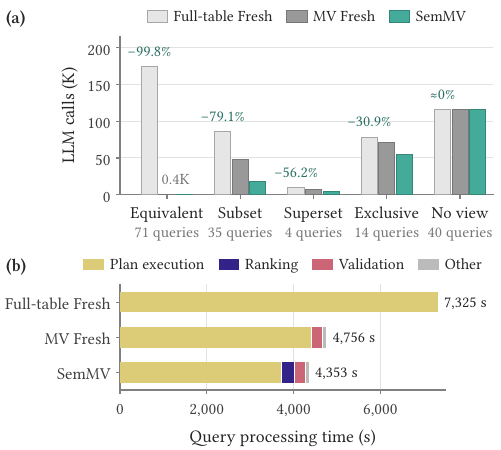}
  \Description{Two panels. The upper panel is a grouped bar chart of the LLM calls of Full-table Fresh, MV Fresh, and \sys{} for the queries answered under an equivalent, subset, superset, or exclusive relation and for the queries without a reusable view. The lower panel is a horizontal stacked bar chart of the query processing time of the three systems, split into plan execution, ranking, validation, and other time.}
  \vspace{-1.5em}
  \caption{(a)~End-to-end LLM calls of the queries, including validation and excluding maintenance, by the relation under which \sys{} answers a query; percentages: change of \sys{} relative to Full-table Fresh. (b)~Query processing time by stage.}
  \vspace{-1em}
  \label{fig:e2e-reuse}
\end{figure}

\textit{\sys{} saves LLM calls under all four relations, but the contribution of each relation to the savings differs.}
\autoref{fig:e2e-reuse}(a) shows the LLM calls of Full-table Fresh, MV Fresh, and \sys{} by the relation under which \sys{} answers a query.
Under an equivalent relation, \sys{} eliminates 99.8\% of the calls of the affected queries; under a subset, superset, and exclusive relation, it eliminates 79\%, 56\%, and 31\%, respectively.
The 40 queries without a reusable view account for 25\% of the calls of Full-table Fresh and thus bound the attainable saving at 75\%.

\textit{The two-sided scan algorithm yields savings beyond those obtained from the views alone, with recall and precision over the complete workload within 0.1 percentage points of MV Fresh.}
On the 52 queries that both systems answer under the same subset, superset, or exclusive relation, \sys{} issues 40\% fewer LLM calls than MV Fresh (75K vs.\ 125K); over the complete workload, it issues 20\% fewer calls and achieves a 10\% lower query latency (\autoref{tab:e2e}).
Measured against the ground truth and averaged over the ten traces, the recall and the precision are 93.54\% and 59.45\% for \sys{}, compared with 93.56\% and 59.52\% for MV Fresh.
\autoref{sec:eval:algo} evaluates the algorithm in isolation.

\label{sec:eval:e2e:profiling}
\textit{The overhead that reuse introduces in \sys{} is small relative to the execution time that it saves.}
\autoref{fig:e2e-reuse}(b) decomposes by stage the query processing time of Full-table Fresh, MV Fresh, and \sys{}, which, unlike the query latency, excludes the queueing delay.
Summed over the 164 queries, the processing time decreases from 7,325\,s for Full-table Fresh to 4,756\,s for MV Fresh and to 4,353\,s for \sys{}, which is 41\% below Full-table Fresh.
Reuse adds two stages that Full-table Fresh does not have.
Validation accounts for 252\,s in both MV Fresh and \sys{} (1.5\,s per query on average), corresponding to 5.8\% of the processing time of \sys{}.
The ranking step of the two-sided scan algorithm, in which the cross-encoder reranker scores 126K residual rows with one forward pass each, adds a further 290\,s (6.7\%), but the algorithm reduces the time of plan execution by 692\,s, from 4,417\,s for MV Fresh to 3,725\,s for \sys{}, and thus more than offsets this step.

\subsubsection{Maintenance Policies}
\label{sec:eval:e2e:maintenance}

\begin{figure}[t]
  \centering
  \includegraphics[width=\columnwidth]{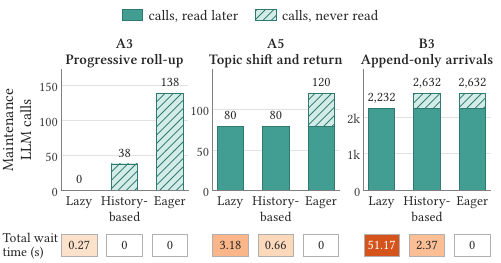}
  \Description{Three bar charts side by side, one for each of the traces A3, A5, and B3. Each chart shows the maintenance LLM calls of lazy, history-based, and eager maintenance as a stacked bar, split into calls whose result a later query reads and calls whose result is never read. Below each bar, a shaded cell gives the total wait time of the queries in seconds; eager maintenance has a wait time of zero in all three traces, and lazy maintenance has the longest wait time.}
  \vspace{-1.5em}
  \caption{Maintenance LLM calls and total query wait time for maintenance under the three maintenance policies on A3, A5, and B3; y-axis ranges differ per trace.}
  \vspace{-1em}
  \label{fig:maintenance-case}
\end{figure}

\textit{The preferable maintenance policy depends on how the reuse of views evolves over the workload.} The three policies (\autoref{sec:maintenance}) trade the number of maintenance LLM calls against the time that queries wait for on-demand refreshes, and a case study of three traces, A3, A5, and B3 (\autoref{fig:maintenance-case}), illustrates the conditions under which each policy is preferable.

\textit{Lazy maintenance is preferable when queries shift away from the views affected by a write.} In A3, no query reads a view after a write that requires LLM calls to refresh it, so lazy maintenance issues no maintenance call and delays one query by 0.27\,s, whereas none of the 38 history-based and 138 eager calls is read. \textit{The history-based policy is preferable when only some of the affected views are reused.} In A5, it issues the same 80 calls as lazy maintenance and reduces the number of blocked queries from seven to one (0.66\,s instead of 3.18\,s of total wait), whereas eager maintenance issues 40 calls that no query reads. \textit{Eager maintenance is preferable when views are reused periodically.} In B3, whose query sequence repeats four times and reads every view in each repetition, eager maintenance issues the same 2,632 calls as the history-based policy without its 2.37\,s of wait, whereas lazy maintenance blocks 21 of the 32 queries for 51.17\,s. The 400 calls of both policies that no query reads refresh a view after its last read, because the trace ends before the next repetition would read the view; in B1--B3, such refreshes account for 730 of the 1,159 (history-based) and 734 of the 1,353 (eager) calls that no query reads over all ten traces.

\subsection{Relation Validation}
\label{sec:eval:validation}

We next isolate the relation validator (\autoref{sec:reuse:validation}) from the rest of the system and investigate whether it conservatively judges the relations between predicates to reduce the risk of incorrect reuse.
In addition, we quantify the contributions of candidate pruning and of the counterexample check to its accuracy and its cost.

\paragraph{Settings}
We use all distinct query--view predicate pairs over the same table in the ten traces, 70 from the Execution stage and 149 from the History stage (35 and 82 of them independent), each labeled with the relation declared by the benchmark.
An outcome that deviates from the declared relation is a \emph{false reuse} (reuse for an independent pair), a \emph{wrong relation}, or a \emph{miss} (no reuse despite a relation); every method judges each ordered pair separately, and results are medians of three runs, in each of which the four variants of the validator share the responses of the LLM.

\begin{table}[t]
  \caption{Accuracy and cost of relation validation on the predicate pairs of the Execution and History stages. Prune: candidate pruning; Judge: relation judgment; Check: counterexample check; Pairs: pairs passed to relation judgment; FR: false reuse; WR: wrong relation; Tokens: input tokens.
  }
  \vspace{-1em}
  \label{tab:validation}
  \setlength{\tabcolsep}{2.5pt}
  \begin{tabular*}{\columnwidth}{@{\extracolsep{\fill}}l r r r r r r r@{}}
    \toprule
     &  &  & \multicolumn{3}{c}{Errors} & \multicolumn{2}{c}{LLM cost} \\
    \cmidrule(lr){4-6} \cmidrule(l){7-8}
    Method & Pairs & Correct & FR & WR & Miss & Calls & Tokens \\
    \midrule
    \multicolumn{8}{@{}l}{\emph{Execution stage (70 pairs)}} \\
    Full validator & 61 & 68 & 0 & 0 & 2 & 421 & 122K \\
    Judge + Check & 70 & 68 & 0 & 0 & 2 & 442 & 130K \\
    Prune + Judge & 61 & 66 & 2 & 1 & 1 & 61 & 30K \\
    Judge & 70 & 65 & 3 & 1 & 1 & 70 & 35K \\
    \cmidrule{1-8}
    SemReuse & 63 & 47 & 5 & 9 & 9 & 96 & 14K \\
    SemWeave & 70 & 45 & 10 & 12 & 3 & 70 & 17K \\
    \midrule
    \multicolumn{8}{@{}l}{\emph{History stage (149 pairs)}} \\
    Full validator & 130 & 139 & 0 & 0 & 10 & 718 & 211K \\
    Judge + Check & 149 & 139 & 0 & 0 & 10 & 749 & 223K \\
    Prune + Judge & 130 & 129 & 12 & 2 & 6 & 130 & 64K \\
    Judge & 149 & 128 & 13 & 2 & 6 & 149 & 74K \\
    \cmidrule{1-8}
    SemReuse & 124 & 112 & 13 & 13 & 11 & 242 & 35K \\
    SemWeave & 149 & 97 & 31 & 18 & 3 & 149 & 36K \\
    \bottomrule
  \end{tabular*}
\end{table}

\paragraph{Results}
\textit{The full validator judges relations conservatively: on the evaluated pairs, its errors are limited to missed relations, which forgo reuse but do not introduce incorrect reuse.}
As \autoref{tab:validation} shows, the full validator returns the correct outcome for 68 of the 70 Execution pairs (97.1\%) and for 139 of the 149 History pairs (93.3\%).
All of its errors are misses, which only exclude the view from reuse, in accordance with its design principle.
In contrast, SemReuse and SemWeave accept an incorrect relation for 14 to 49 pairs per stage; SemReuse mitigates such errors by auditing sampled reused decisions during execution, at the cost of additional LLM calls (its one-time calibration is excluded from \autoref{tab:validation}).

\textit{The counterexample check (Check) effectively mitigates the risk of incorrect reuse, while candidate pruning (Prune) reduces the cost of validation without affecting its accuracy.}
Without the check (Prune + Judge), the validator accepts an incorrect relation for 3 Execution and 14 History pairs; the check rejects all of them and withdraws two correct relations in the History stage.
The check typically adds 12 LLM calls per reusable relation, issued in parallel, and thus increases the calls of validation by a factor of 6.9 and 5.5, whereas validation takes 1.5\,s per query in the end-to-end experiments (\autoref{sec:eval:e2e:contribution}).
Pruning removes only independent pairs (9 and 19), leaves the outcomes unchanged, and saves 4\% to 5\% of the calls; across the three runs, the outcomes differ in at most two pairs per stage.

\subsection{Two-Sided Scan Algorithm}
\label{sec:eval:algo}

Three experiments examine the two-sided scan algorithm (\autoref{sec:residual}) on individual view--query pairs: its cost and quality relative to an exhaustive evaluation of the residual rows and to existing reuse systems (\autoref{sec:eval:reuse}), its stopping rule in comparison with simpler rules (\autoref{sec:eval:stopping}), and the contribution of its components (\autoref{sec:eval:ablation}).

\paragraph{Settings}
We use the 366 ordered view--query predicate pairs over the same table whose declared relation is subset (156), superset (156), or exclusive (54); equivalent pairs leave no residual rows and are omitted.
The relation of each pair is given to all methods, which excludes the effect of the validator on the results.
Unless stated otherwise, we use the \emph{Controlled Llama} setting, in which every method reads the decisions recorded once from Llama-3.3-70B-Instruct for all 66 predicates instead of calling the LLM, and thus observes identical decisions for every row and predicate.

\subsubsection{Reuse on View--Query Pairs}
\label{sec:eval:reuse}

We first examine whether the two-sided scan algorithm reduces the LLM calls on the residual rows while meeting its quality target, comparing \sys{} with all baselines except SemWeave, which treats the residual rows as MV Fresh does.
In \autoref{tab:reuse-main}, calls are totals and recall and precision are means over the pairs of each relation type.
For robustness, \emph{Controlled GT} replaces the recorded decisions with the GT labels, and \emph{Real} uses live LLM calls.

\begin{table}[t]
  \caption{Cost and quality on the 366 view--query pairs in the Controlled Llama setting. Recall and precision are relative to MV Fresh on the residual rows and to Full-table Fresh on the full table.}
  \vspace{-1em}
  \label{tab:reuse-main}
  \setlength{\tabcolsep}{2.5pt}
  \begin{tabular*}{\columnwidth}{@{\extracolsep{\fill}}l r r r r r r@{}}
    \toprule
     & \multicolumn{3}{c}{Residual rows} & \multicolumn{3}{c}{Full table} \\
    \cmidrule(lr){2-4} \cmidrule(l){5-7}
    Method & Calls & Recall & Prec. & Calls & Recall & Prec. \\
    \midrule
    \multicolumn{7}{@{}l}{\emph{Subset (156 pairs)}} \\
    \textbf{\sys{}} & 192K & 0.976 & 0.986 & 192K & 0.893 & 0.986 \\
    MV Fresh & 278K & 1.000 & 1.000 & 278K & 0.915 & 1.000 \\
    SemReuse & 278K & 1.000 & 1.000 & 480K & 0.999 & 1.000 \\
    SemViews & 217K & 0.994 & 0.992 & 361K & 0.987 & 0.992 \\
    \midrule
    \multicolumn{7}{@{}l}{\emph{Superset (156 pairs)}} \\
    \textbf{\sys{}} & 229K & 0.980 & 0.986 & 229K & 0.990 & 0.936 \\
    MV Fresh & 361K & 1.000 & 1.000 & 361K & 1.000 & 0.944 \\
    SemReuse & 361K & 1.000 & 1.000 & 419K & 1.000 & 0.995 \\
    SemViews & 242K & 0.942 & 0.982 & 297K & 0.980 & 0.987 \\
    \midrule
    \multicolumn{7}{@{}l}{\emph{Exclusive (54 pairs)}} \\
    \textbf{\sys{}} & 87K & 0.982 & 0.985 & 87K & 0.634 & 0.985 \\
    MV Fresh & 142K & 1.000 & 1.000 & 142K & 0.647 & 1.000 \\
    SemReuse & 142K & 1.000 & 1.000 & 211K & 0.998 & 1.000 \\
    SemViews & 102K & 0.980 & 0.990 & 148K & 0.985 & 0.990 \\
    \midrule
    \multicolumn{7}{@{}l}{\emph{All (366 pairs)}} \\
    \textbf{\sys{}} & 508K & 0.979 & 0.986 & 508K & 0.896 & 0.965 \\
    MV Fresh & 781K & 1.000 & 1.000 & 781K & 0.912 & 0.976 \\
    SemReuse & 781K & 1.000 & 1.000 & 1,110K & 0.999 & 0.998 \\
    SemViews & 562K & 0.970 & 0.987 & 807K & 0.984 & 0.990 \\
    \bottomrule
  \end{tabular*}

  \smallskip
  \raggedright
\end{table}

\paragraph{Results}
\textit{The two-sided scan algorithm saves 35.0\% of the LLM calls on the residual rows while its recall and precision on the residual rows (residual recall and precision), measured against the decisions of MV Fresh (\autoref{sec:background:metrics}), are 0.979 and 0.986.}
As the left part of \autoref{tab:reuse-main} shows, \sys{} issues 508K calls on the residual rows, compared with 781K for MV Fresh; the saving amounts to 30.9\%, 36.6\%, and 38.7\% for subset, superset, and exclusive pairs, respectively.
Of the 366 pairs, 350 meet the target $\gamma$ on both metrics.
Of the remaining 16 pairs, 13 miss the target in residual recall only and 3 in residual precision only; the shortfall is at most 0.027 in residual recall and 0.037 in residual precision.
These deviations arise because the stopping rule enforces $\gamma$ on the estimated rather than the realized recall and precision: it infers the error rate of the unjudged rows of a side from the most recently judged ones (\autoref{sec:residual:stopping}), and the realized value falls below the estimate when the unjudged rows contain more errors than this inference indicates.

\textit{Over the full table, \sys{} saves 58.9\% of the LLM calls of Full-table Fresh, while the recall and precision of its whole answer (full-table recall and precision), measured against Full-table Fresh, remain within 0.023 of the upper bound attained by MV Fresh.}
As the right part of \autoref{tab:reuse-main} shows, reusing the view without the two-sided scan algorithm, as MV Fresh does, already saves 36.8\% of the 1,236K calls of Full-table Fresh, and the algorithm raises this saving to 58.9\%.
The quality of \sys{} over the full table is bounded by that of MV Fresh, and this bound lies below Full-table Fresh because of the limited capability of the LLM: on some rows, its decisions are incorrect and unstable across related predicates, so that the decisions for the view predicate and the query predicate contradict the relation between the two.
Under a subset relation, for example, the LLM may accept for the query predicate a row that it rejected for the view predicate; the rewritten plan excludes this row from the answer without an LLM call, and since the row is not a residual row, no evaluation of the residual rows can recover it.
Such inconsistencies occur for 336 of the 366 pairs.
They limit the full-table recall of MV Fresh to 0.915 for subset pairs and to 0.647 for exclusive pairs; analogously, rows that the view includes but the LLM rejects limit its full-table precision to 0.944 for superset pairs.
The two-sided scan algorithm changes these values by at most 0.023.
SemReuse and SemViews additionally issue LLM calls on rows whose answer the view determines in order to verify the reused decisions; they therefore save 10.2\% and 34.7\% of the calls of Full-table Fresh, at a full-table recall and precision of at least 0.98.

\textit{The results remain stable when the recorded decisions are replaced by the reference labels or by live LLM calls.}
In Controlled GT, \sys{} issues 35.4\% fewer calls than MV Fresh at a mean residual recall of 0.982, and 354 pairs meet the target on residual recall; the remaining 12 pairs fall short by at most 0.017.
In Real, it issues 34.2\% fewer calls than MV Fresh, and 353 pairs meet the target on residual recall, measured against the recorded decisions; the decision of the LLM differs from the recorded one for 0.35\% of the calls.
We include this setting because, in live execution, the two-sided scan algorithm issues its calls concurrently and acts on the decisions in the order in which they return, so as to reduce the latency of the scan; a replay of recorded decisions does not capture this behavior.
The calls that are in flight when the scan stops have then already been issued and cannot be withdrawn, 29 per pair on average, which accounts for the slightly smaller reduction in Real.
% TODO: one Real run so far; add the variation across repeated Real runs.

\subsubsection{Stopping Rule}
\label{sec:eval:stopping}

We compare the stopping rule of \sys{} with simpler rules that judge the ranking from the top and with two oracles, all under the same ranking.
\emph{Fixed fraction} judges the top 25\%, 50\%, or 75\% of the ranking, and \emph{Consecutive negatives} stops after $K \in \{16, 32, 64\}$ consecutive negatives from the LLM; both reject all unjudged rows.
The oracles know all decisions of the LLM and judge the shortest contiguous range of the ranking with which a pair meets $\gamma$: the \emph{one-sided oracle} judges a prefix of the ranking and rejects all unjudged rows, whereas the \emph{two-sided oracle}, like \sys{}, also accepts the unjudged rows above this range.

\begin{figure}[t]
  \centering
  \includegraphics[width=\columnwidth]{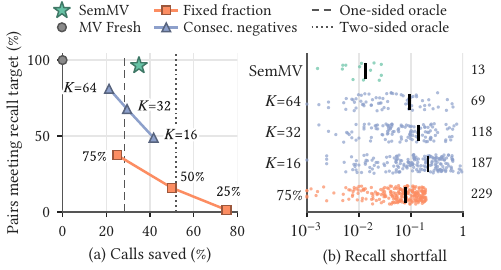}
  \Description{Two panels side by side.
  The left panel is a scatter plot of the calls saved against the share of pairs that reach the recall target, with one mark per stopping rule and two vertical lines for the oracles.
  The right panel shows, for five stopping rules, one dot per pair below the target at its recall shortfall on a logarithmic axis.}
  \vspace{-1.5em}
  \caption{Stopping rules on the 366 view--query pairs. (a)~LLM calls saved relative to MV Fresh and share of the pairs whose residual recall reaches $\gamma$; vertical lines mark the two oracles. (b)~Shortfall of residual recall below $\gamma$, clipped at $10^{-3}$; black bars mark the mean, and numbers count the pairs below $\gamma$.}
  \vspace{-1em}
  \label{fig:stopping}

  \smallskip
  \raggedright
\end{figure}

\paragraph{Results}
\textit{Among the compared rules, only the stopping rule of \sys{} combines a substantial saving with a high share of pairs whose residual recall reaches $\gamma$.}
As \autoref{fig:stopping}(a) shows, \sys{} saves 35.0\% of the calls of MV Fresh while the residual recall of 96.4\% of the pairs reaches $\gamma$, whereas none of the simpler configurations attains both: all those that save at least 29.5\% of the calls meet the target on at most 67.8\% of the pairs.
Its saving exceeds that of the one-sided oracle (28.3\%) and amounts to about two thirds of that of the two-sided oracle (52.1\%). \textit{For the pairs on which \sys{} does not meet the target, the shortfall of residual recall below $\gamma$ is small.}
As \autoref{fig:stopping}(b) shows, \sys{} falls short of the target on 13 pairs by at most 0.027, whereas Consecutive negatives with $K=64$ falls short on 69 pairs by up to 0.642.

\subsubsection{Ablation Study}
\label{sec:eval:ablation}

To attribute the savings of \sys{} to the components of the two-sided scan algorithm, we remove or replace one component at a time.
In \autoref{tab:ablation}, CE denotes the cross-encoder score that is used by \sys{}, NLI a natural language inference score (nli-deberta-v3-large~\cite{he2021debertav3,nlidebertav3largemodelcard}), and RRF the reciprocal-rank fusion~\cite{cormack2009reciprocal} of the two rankings.

\begin{table}[t]
  \caption{Ablation of the two-sided scan algorithm on the 366 view--query pairs. Saved: LLM calls saved relative to MV Fresh; Rec.\ ${\geq}\,\gamma$ (Prec.\ ${<}\,\gamma$): pairs whose residual recall reaches $\gamma$ (whose residual precision is below $\gamma$). Random order: mean over five seeds, range in parentheses.}
  \vspace{-1em}
  \label{tab:ablation}
  \small
  \setlength{\tabcolsep}{0pt}
  \begin{tabular*}{\columnwidth}{@{\extracolsep{\fill}}l r r r@{}}
    \toprule
    Variant & Saved & Rec.\ ${\geq}\,\gamma$ & Prec.\ ${<}\,\gamma$ \\
    \midrule
    \textbf{\sys{}} & 35.0\% & 353 & 3 \\
    \midrule
    \multicolumn{4}{@{}l}{\emph{Ranking}} \\
    NLI only & 23.2\% & 285 & 35 \\
    CE + NLI (RRF) & 33.1\% & 350 & 10 \\
    Random order & 13.6\% (13.5--13.6) & 283 (273--294) & 54 (48--59) \\
    \midrule
    \multicolumn{4}{@{}l}{\emph{Probing and stopping}} \\
    Bottom side only & 19.8\% & 352 & 0 \\
    No probes, middle split & 28.5\% & 360 & 2 \\
    Jeffreys bound only & 30.2\% & 362 & 3 \\
    Mean window only & 34.0\% & 354 & 3 \\
    \midrule
    \multicolumn{4}{@{}l}{\emph{Offline reference}} \\
    Oracle order & 88.3\% & 366 & 0 \\
    \bottomrule
  \end{tabular*}

  \smallskip
  \raggedright
\end{table}

\paragraph{Results}
\textit{Both sides of the scan contribute to the savings.}
As \autoref{tab:ablation} shows, restricting the algorithm to the bottom side lowers the saving from 35.0\% to 19.8\%, while the number of pairs that meet the recall target decreases only from 353 to 352.
\textit{The quality of the ranking accounts for a large part of the savings.}
With the CE ranking, \sys{} saves 35.0\% of the calls, compared with 13.6\% under a random order, 23.2\% under the NLI score, and 33.1\% under the fusion of the CE and NLI scores, whereas the oracle order, which ranks all positives first, saves 88.3\%.
\textit{The probe-based split and the stopping rule increase the savings at the expense of a small number of pairs below the recall target.}
Fixing the split at the middle instead of placing it by the probes lowers the saving from 35.0\% to 28.5\%, and relying on a single estimate in the stopping rule lowers it to 30.2\% (Jeffreys bound) or 34.0\% (mean window); in exchange, these variants meet the recall target on at most nine additional pairs.

\section{Related Work}
\label{sec:related}

\paragraph{Semantic query processing engines}
Semantic query processing engines extend declarative queries with operators whose natural-language conditions are evaluated by an LLM~\cite{patel2025lotus,liu2024palimpzest,russo2026abacus}. Other systems process collections of unstructured documents~\cite{shankar2025docetl,anderson2025aryn,wang2025unify,wang2025aop,arora2023evaporate,lin2025zendb,urban2024eleet}, invoke LLMs from SQL queries~\cite{cheng2023binder,liu2024suql,glenn2024blendsql,zhao2025hybrid,saeed2024galois,liskowski2026cortex,dorbani2025beyond,chung2026proxy,dai2024uqe}, or query multi-modal data~\cite{jo2024thalamusdb,urban2024caesura,chen2023symphony}.

\paragraph{Optimization of individual semantic queries}
Existing optimizations reduce the cost of an individual semantic query and reuse model decisions only for identical computations. They select the models, implementations, and operator orders of a plan~\cite{russo2026abacus,sun2025quest,qi2026sema,wei2026multi,zhu2026nirvana,ha2026cadenza}, accelerate semantic joins~\cite{zhu2026bas,zeighami2026featurized}, replace model calls by an inexpensive proxy model or a sample under quality or budget constraints~\cite{kang2017noscope,lu2018probabilistic,kang2020supg,kang2021abae,yang2022core,ding2022efficient,chen2024frugalgpt,zeighami2025bargain,shankar2026task,chung2026proxy,zhang2026scaledoc,hou2026csv,kim2026filtering,zou2026oasis}, or batch rows and reuse shared prompt prefixes during inference~\cite{cheng2023batch,liu2025optimizing,zheng2026batchllm}. These techniques are complementary to \sys{}, whose two-sided scan algorithm likewise ranks rows with an inexpensive model but applies only to the residual rows that a view leaves undecided (\autoref{sec:residual}).

\paragraph{Semantic caching of LLM responses}
Semantic caches return the stored response of a semantically similar earlier prompt~\cite{bang2023gptcache,gill2025meancache,liu2026semcache,schroeder2026vcache} and can answer the per-row requests of a semantic filter, but they are unaware of predicate relations, query plans, and table versions. A hit returns the stored answer of a similar prompt as the entire response, so subset, superset, and exclusive relations remain unexploited, and similarity caches have been reported to miss the quality targets on most rephrased queries~\cite{hassanzadeh2026semviews}. Moreover, the optimizer cannot determine before plan selection which rows a cache will answer, and a row whose text changes only slightly may receive the decision for its previous content.

\paragraph{Reuse of results across semantic queries}
Reusing stored results across queries requires determining which stored results apply to a new query. Most existing approaches determine this symbolically or by exact matching, which does not extend to differently worded semantic queries: semantic caching and view matching test the containment of selection predicates~\cite{dar1996semantic,keller1996predicate,goldstein2001optimizing,halevy2001answering}, ML inference systems store model outputs and reevaluate later predicates over them~\cite{xu2022eva,jin2024aidb}, and LLM-based systems reuse extracted attributes, condition indices, or cached predictions~\cite{lin2026annoindex,wang2026jevdb,dorbani2025beyond}. Concurrently with our work, several systems reuse the stored decisions of earlier semantic queries. SemWeave~\cite{mahmood2026semweave} infers filter relations with an LLM and reuses the implied decisions without row-level verification. SemReuse~\cite{trantruong2026semreuse} audits rewritten results with stratified samples and evaluates further rows when the quality targets cannot be certified. SemViews~\cite{hassanzadeh2026semviews} uses earlier labels as ranking features and certifies each answer with fresh samples. OCTOPUS~\cite{zhang2026octopus} derives later decisions from stored model judgments through rules such as synonymy. By comparison, \sys{} conservatively judges the relation between a new predicate and the predicate of a view (\autoref{sec:reuse:validation}) and evaluates the residual rows with the two-sided scan algorithm (\autoref{sec:residual}). Moreover, the concurrent systems handle data changes only within later queries and do not refresh the stored decisions: SemReuse evaluates appended rows as part of the next query and masks deleted ones, and SemViews treats new rows as unlabeled, whereas \sys{} refreshes views incrementally under eager, lazy, and history-based policies that determine when each view is refreshed (\autoref{sec:maintenance}).

\paragraph{Materialized view maintenance}
Relational view maintenance determines which parts of a view an update requires to be recomputed and when the recomputation takes place. Incremental maintenance derives the change of a view from the changes of its base tables~\cite{blakeley1986efficiently,gupta1995maintenance,blakeley1989updating}, deferred maintenance postpones the refresh beyond the update transaction~\cite{colby1996deferred,zhou2007lazy}, and later work assigns maintenance policies per view~\cite{colby1997supporting}, defers part of the pending changes~\cite{he2005asymmetric}, or refreshes only the most beneficial views within a maintenance window~\cite{kotidis1999dynamat}. Views over ML models are maintained as their data changes~\cite{deshpande2006mauvedb,koc2011incrementally}, ML-based enrichment is deferred to query time~\cite{ghosh2022jenner}, and cloud data pipelines refresh derived tables incrementally as their sources change~\cite{sotolongo2025streaming,yadav2026enzyme}.

\section{Conclusion}
\label{sec:conclusion}

We presented \sys{}, a system that materializes the decisions of semantic filters as views, reuses them across related queries, and maintains them as the underlying data evolve, thereby reducing the cost of semantic query processing. \sys{} conservatively validates the relation of a query to a view before reuse, reduces the LLM calls on the residual rows with the two-sided scan algorithm, and refreshes stale views under configurable maintenance policies. The evaluation on ten workload traces over real-world data from three domains compares \sys{} end to end with full re-execution and existing reuse systems and analyzes its components separately. Future work will extend semantic materialized views to other semantic operators, such as semantic joins and semantic maps, for which reuse and maintenance raise further challenges.

% \begin{acks}
% This work was supported by the [...] Research Fund of [...] (Number [...]).
% %
% Additional funding was provided by [...] and [...].
% %
% We also thank [...] for contributing [...].
% \end{acks}

\clearpage

\bibliographystyle{ACM-Reference-Format}
\bibliography{ref}

\end{document}